\documentclass{aa}  

\usepackage{graphicx}
\usepackage{natbib}
\usepackage{txfonts}
\usepackage{lipsum}
\usepackage{subcaption}         
\usepackage{lscape}             
\usepackage{placeins}           

\usepackage{hyperref}
\usepackage{xcolor}

\newcommand{\Gaias}{\textit{Gaia} }

\newcommand{\combofit}{\texttt{combofit} }
                                
\begin{document}

   \title{Intrinsic multiplicity of OB stars from Gaia DR4 epoch astrometry: binary fraction and period distributions across mass and age}
   \titlerunning{Intrinsic multiplicity of OB stars from Gaia DR4 epoch astrometry}
%
%
%

   \author{J. Vrancken\inst{1}\corrauth{jasmine.vrancken@kuleuven.be} 
            \and H. Sana\inst{1,2}
        }

    \institute{Institute of Astronomy, KU Leuven, Celestijnenlaan 200D, 3001, Leuven, Belgium
    \and Leuven Gravity Institute, KU Leuven, Celestijnenlaan 200D, box 2415, 3001, Leuven, Belgium
   }

   \date{Received December 11, 2026}

 
  \abstract
   {Binary statistics of massive stars serve as a crucial input for binary evolution theories and population synthesis models. Nevertheless, orbital period distribution of massive binaries has so far been constrained by small samples, in particular for periods longer than $\sim$100 days. \Gaias DR4 epoch astrometry now enables the analysis of a large, homogenous sample in this period range.}
   {We aim to constrain the binary fraction and orbital period distribution of OB stars as a function of primary mass and age, using a large homogenous sample characterized by SDSS-V and \Gaias DR4.} 
   {We fit astrometric orbital solutions to the \Gaias DR4 epoch astrometry and combine them with masses and ages from an SDSS-V catalogue of OB stars. We derive our four-dimensional selection function by deploying our binary detection and orbital fitting approach on $10^6$ simulated binaries covering the parameter space that we investigate. This allows us to constrain the intrinsic binary fraction and orbital parameter distribution as a function of the stellar masses, orbital periods and sample distances.  We search our sample for mass and age dependence of the period distributions with a Kuiper test.}
   {Within 100 and $\sim$2~000 days, we obtain bias corrected binary fractions of 21.9--25.4\% for primary masses between 2.8 and 47~$M_\odot$. Our sample contains $\sim$5~500 characterized binaries, of which 72 binaries have $M > 15~M_\odot$ and $P > 100$~d within 3~kpc, substantially extending the number of massive binaries at long periods and complementing spectroscopic samples at shorter periods. When combined with the short period constraints of previous studies, the period distribution is not well described by a single power law $f(\log P) \propto (\log P)^{-0.55}$ over $\log P \in [0.15, 3.5]$; an additional exponential cutoff is required. We find a hint of age dependence in the period distribution and binary fraction of our highest mass bin (15--47$M_\odot$), however, no statistically significant dependence on age, neither at 2--6~Myr for the high mass stars nor up to $\sim$400~Myr for the intermediate mass stars.}
   {}


   \maketitle

\nolinenumbers
\section{Introduction}
Binary evolution and interactions play a significant role in the evolution of massive stars \citep[see references in][]{marchantEvolutionMassiveBinary2024a}.
Therefore, the evolution of massive stars can not be treated as single star evolution, and it is crucial to understand the binary properties.
Furthermore, these massive stars are the sources of astronomical phenomena, such as gravitational waves, X-ray binaries, supernovae, and gamma ray bursts \citep{podsiadlowski_presupernova_1992, claeys_binary_2011, roulet_inferring_2024, wang_ultracompact_2026}.
The presence of this multiplicity also alters the evolution and study of e.g., galaxy evolution (e.g., stellar feedback \citep{mcleod_observations_2026}) and the input for population synthesis codes \citep{Vanbeveren_book, eldridge_binary_2017, agrawal_explaining_2022}.

It is already well established that the binary fraction increases significantly from the lower mass to the massive star regime \citep{raghavanSURVEYSTELLARFAMILIES2010a, moe_early-type_2015, moeMindYourPs2017a}.
For massive O stars this binary fraction even reaches $>90$\% \citep{sana_southern_2014}.
However, the binary properties as a function of primary mass, orbital period, age, eccentricity, mass ratio and metallicity are not yet fully characterized.

Up to now the number of characterized binaries in a homogeneous sample was still very limited.
The binary fractions and orbital period distributions discussed in \citet{sanaBinaryInteractionDominates2012b} only covered a sample of 70 O-type stars of which 40 of them were observed as a binary through spectroscopy.
This is where the Sloan Digital Sky Survey-V \citep[SDSS-V][]{collaboration_twentieth_2026} and the fourth data release of \Gaias \citep[DR4,][]{gaiacollaboration_gaia_2016, Brown2026} come into play.
In a recent paper, a catalog of $\sim$ 65~000 OB stars in the Galactic Disk observed with SDSS has been published \citep{rix_stellar_2026}.
In addition, \Gaias DR4 released the individual epoch astrometry from all targets observed with \textit{Gaia}.
Combining both makes it ideal to analyze a large homogeneous sample of massive stars to detect and characterize astrometric binaries.

In this project we will analyze and characterize a homogeneous sample of massive star binaries from an all-sky survey of our Milky Way as a function of their evolutionary age and primary masses.
To detect and characterize the binaries in the sample, we will focus on astrometric binaries using the epoch astrometry from \Gaias DR4.
With this we will measure the intrinsic multiplicity properties, more specifically the orbital period distributions to benchmark binary statistics.

The sample and the data are presented in Sect.~\ref{sec:sdss} and \ref{sec:dr4}.
The completeness of the astrometric binaries in comparison to the intrinsic sample of binaries is discussed in Sect.~\ref{sect:mock}.
The results are described in Sect.~\ref{sec:results}.
Finally, the discussion and conclusion can be found in Sect.~\ref{sec:disc}.

\begin{table*}[t]
    \caption{Number of targets and mass binning adopted in this work.}
    \label{tab:massbins}
    \centering
    \begin{tabular}{ccccccc}
    \hline \hline
         \rule{0pt}{3ex}Regime & Mass ranges [$M_\odot$] & Label & $N_\mathrm{SDSS}$ & $N_\texttt{combf}$ & $N_\mathrm{binaries}^{5\,\mathrm{kpc}}$ & $N_\mathrm{binaries}^{3\,\mathrm{kpc}}$\rule[-1.5ex]{0pt}{0pt} \\
    \hline 
         High Mass & (15, 47] & HM1 & 3183 & 3160 & 117 & 72 \\
                   & (8, 15]  & HM2 & 7673 & 7630 & 414 & 271 \\
        \hline 
             Intermediate Mass  & (5, 8] & IM1 & 23~854 & 23~727 & 1~317 & 878 \\
            & (2.8, 5] & IM2 & 60~464 & 59~920 & 3~627 & 2~208 \\
        \hline
         Total & (2.8, 47] & - & 95~174 & 94~437 & 5~475 & 3~429 \\
    \hline
    \end{tabular}
    \tablefoot{Binaries have been grouped into high and intermediate mass regimes according to their primary mass. The column labeled $N_\mathrm{SDSS}$ is the total number of systems from SDSS-V for each mass bin, and $N_\texttt{combf}$ is the number of targets analysed with \texttt{combofit}. $N_\mathrm{binaries}^{3,\mathrm{kpc}}$ and $N_\mathrm{binaries}^{5\,\mathrm{kpc}}$ are the numbers of binaries within 3 and 5~kpc, respectively.}
\end{table*}

\section{SDSS-V OBA sample}
\label{sec:sdss}
To study the intrinsic multiplicity properties of OBA stars we need a sample that is as homogeneous and complete as possible.
In the recently published work from \citet{rix_stellar_2026} they published a catalog of 149~714 targets of which $\sim$65~000 are OB stars in the Galactic Disk using the SDSS-V spectroscopic survey. 
For stars with an effective temperature above 10~000 K and brighter than $G=16$ mag, the catalog should be close to complete according to the sample selection by \citet{zari_mapping_2021}.
The selection is, however, highly dependent on the fiber assignments of SDSS-V. 
Nevertheless, \citet{rix_stellar_2026} has shown that the selection function is roughly independent of apparent magnitude and that it is roughly $\sim$40\% overall. 
The absolute numbers will not represent the full sample of OB stars, however, the selection is homogeneous and resulting distributions will still represent the intrinsic population of massive stars.
Using the derived stellar parameters from \citet{rix_stellar_2026}, we use the isochrone-posterior initial mass \texttt{Mass\_fit} to be able to probe the orbital parameters as a function of the primary mass. 
To investigate the mass dependency, we bin the catalog into different mass bins as defined in \citet{vrancken_probing_2026} and to ensure completeness we limit ourselves to the targets with a mass above 5 solar masses.
An overview of the available targets per mass bin can be found in Table \ref{tab:massbins} (see $N_\mathrm{SDSS}$).
In a second part of the analysis we will also study the dependency on the age, with a special focus on the youngest systems with ages ranging from 1 to 6 Myr, but also looking at the overall differences in age. 
For the age estimate, we use the Isochrone-posterior age \texttt{logAge\_fit}

\section{\Gaias DR4 epoch astrometry and orbit fitting}
\label{sec:dr4}
\subsection{Astrometry fitting}
We crossmatched the \Gaias DR3 \texttt{source\_id} with DR4 to obtain the DR4 \texttt{source\_id}. 
We included all targets for which we were able to crossmatch the DR4 ID and excluded all targets with a magnitude $G > 16$ mag as listed in DR4. 
As there are slight variations in the reported $G$ mag between DR3 and DR4, this excludes an additional number of targets.
The final sample contains 94~437 targets (see $N_\texttt{combf}$ in Table \ref{tab:massbins}).
Although a significant number of these targets have reported orbital solutions published in the \Gaias DR4 Non-Single Stars (NSS) table, we do not rely on those results and rather fit the astrometric orbit ourselves.
The reason behind this is that we need to have a deep understanding of the selection functions that go into this analysis to be able to fully bias correct our results and compute the intrinsic distributions of the binary population.

To detect and characterize the binaries in this sample, we relied on the epoch astrometry from \Gaias DR4 \citep{gaiacollaboration_gaia_2016,Brown2026}.
We used the COMbined Binary Orbit FItting Tool (\texttt{combofit}) to fit the epoch astrometry using the 5-, 7-, 9- and 12-parameter orbital solutions \citep{el-badryGenerativeModelGaia2024}.
\texttt{combofit}\footnote{\url{https://github.com/hsana}} is a Keplerian orbit fitting package that can combine a wide variety of data types, including Gaia DR 4 epoch astrometry. 
Each target is first fitted using the 5-parameter single star solution and the 7-parameter acceleration solution. 
If the Bayesian information criterion (BIC; \citet{schwarz_estimating_1978}) improves significantly ($\Delta \mathrm{BIC} > 10$) between the single star and 7-parameter solution, the 9-parameter solution is also run. 
For every target we also fit the 12-parameter solution using the highest peak in the periodogram as the starting point.

\subsection{Astrometry selection}
The best fitting solution is selected based on its BIC value. 
This criterion functions as a binary detection and characterization method.
A source is classified as an astrometric binary if its preferred solution is the 12-parameter orbit and it satisfies
\begin{equation}
    e \leq 0.95, \qquad
    P_{\mathrm{orb}} < \Delta t_{\mathrm{DR4}}, \qquad
    \sigma_{P}/P_{\mathrm{orb}} \leq 0.2,
    \label{eq:quality_cuts}
\end{equation}
where $\Delta t_{\mathrm{DR4}}$ is the time span of the \textit{Gaia} DR4 data and $\sigma_{P}$ is the uncertainty on the orbital period.
The most eccentric systems are thrown out because for those systems the fit runs into the upper limit of the eccentricity prior.
If all the above conditions are met, the system is classified as an astrometric binary detection. 
In all other cases, the target is treated as a single star.
With this astrometric fitting tool, we restrict the search to binaries with an orbital period of at least 100 days to reduce the overlap with period aliases from \textit{Gaia}.

\begin{figure*}[t]
    \centering
    \includegraphics[width=0.9\linewidth]{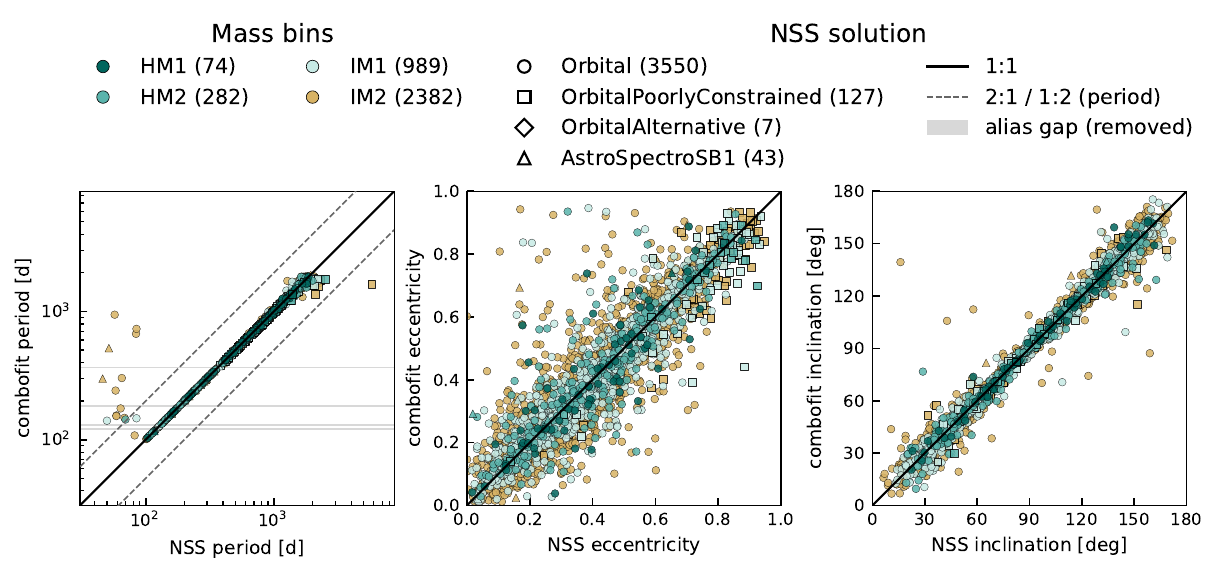}
    \caption{Comparison between the orbital period, eccentricity and inclination from the orbital solutions from \Gaias DR4 NSS two body orbit \textit{vs} the orbital solutions from \combofit. Different colors refer to different mass bins, different markers refer to different NSS solutions.}
    \label{fig:NSS_comparison}
\end{figure*}

\subsection{Removal of period aliases}
\label{sect:alias}
The scanning law, the 1-year period and the scan precession period from \Gaias can introduce period aliases into the observed astrometric solutions.
To overcome this, the systems with periods similar to these aliases and their harmonics need to be removed.
To flag aliases of the \textit{Gaia} scanning law, we used Eq.~(3) of \citet{holl_gaia_2023}:
\begin{equation}
    P_{m,n} = \frac{365.25}{5.8\,m + n}\ \mathrm{d}
    \qquad \mathrm{with} \quad
    \left\{
    \begin{array}{l}
        m = 0, \ldots, 5 \\
        n = -3, \ldots, 5
    \end{array}
    \right.
    \label{eq:aliases}
\end{equation}
As we limited our sample to orbital periods above 100 days, this results in just four alias periods: 
121.75, 130.45, 182.62 and 365.25 days. 
Retrieved periods within 1.5~\% of these alias periods are removed as binaries from our sample.
The influence on the number of rejected binaries as a function of the size of this period window is shown in Fig.~\ref{fig:alias_window}, where we also indicate the chosen 1.5~\% alias window size.

\subsection{Comparison with \Gaias NSS two body orbit}
As a sanity check, we also compare the results from \combofit of our sample with the published results in \Gaias DR4 NSS table of the two body orbit solutions.
More specifically, we compare the orbital period, eccentricity and inclination of both catalogs in Fig.~\ref{fig:NSS_comparison} for the different mass bins and for the different types of NSS solutions.
This shows similar agreement as shown in \citet{janssens2026gaiadr4cataloguecandidate} where a similar analysis also used \Gaias DR4 epoch astrometry and \texttt{combofit}.
We see that there is a very close agreement between the orbital periods recovered from NSS and from \combofit, with a similar result for the inclination, while there is quite some scatter in the eccentricities.

\section{Mock catalogue and completeness}
\label{sect:mock}
To analyze the recovery and completeness of the \texttt{combofit} tool we simulated 100~000 single stars and 100~000 binaries using the \texttt{gaiamock} Python code. 
This contains Python routines to simulate and fit \Gaias epoch astrometry.
For the purpose of this project we only make use of the simulation part of the code. 
We sample primary masses log-uniformly from 1.0 to 59.0 $M_\odot$. 
The binaries are sampled with a flat mass ratio distribution between 0.1 and 1.0, and a flat distribution of orbital period between 10.0 and 3000.0 days, and an eccentricity between 0.0 and 1.0. 
For all stars we simulate main sequence stars, where we used the ZAMS mass-magnitude relation as described in \citet{vrancken_probing_2026}.
Additionally, we only select the targets that would result in an apparent $G$ mag between 5.0 and 16.0 mag, while the stars are being placed at a distance drawn from the Galactic disk model described in \texttt{gaiamock} with a scale height of 300 pc and a distance range between 10 and 7000 pc. 

Targets are drawn from the above distributions with the described selections until the simulated mock catalog consists of 200~000 targets.
All these targets are consecutively analysed using the \texttt{combofit} tool.
The recovery fraction is shown in Fig.~\ref{fig:corner_mock} as a function of input mass ratio, primary mass, orbital period and distance. 
As a function of the primary mass, the recovery fraction increases as the lowest mass end.
This is because the distribution of distances is skewed to closer distances for the lowest mass systems to comply with the apparent $G$ magnitude limit. 
From these results we also see that the tool is successful in identifying the correct orbital period of the system, as the recovery fraction is almost identical when we include only the correctly predicted orbital periods (orange curve) or when we include all detected reliable binaries (red curve). 
The distance vs orbital period plane shows that the range of recoverable orbital periods also narrows with increasing distance.
Mass ratios close to unity always give recovery fractions close to 0, which is what we expect from astrometry.

\begin{figure}
    \centering
    \includegraphics[width=\linewidth]{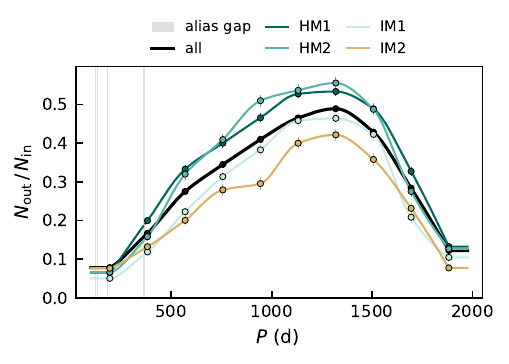}
    \caption{Detection ratio of binaries using \texttt{combofit} as a function of orbital period for the different mass bins.}
    \label{fig:bias_massbin}
\end{figure}


To characterize the biases that are introduced by using the tool, we use the fraction of detected binaries as a function of mass bin, orbital period and distance to bias correct our observed distributions.
These results are summarized in Fig.~\ref{fig:bias_massbin}.
The trends are as we expect; the detection ratio drops significantly once it reaches orbital periods longer than $\sim$1~500 days. 
Only part of the orbit of these long period binaries has been covered during the \Gaias DR4 observation timeline, and therefore the orbit is less constrained.
The decrease in detection ratio for smaller orbital periods is also expected, as closer systems that are similar in mass, will also have a shorter separation, resulting in smaller deviations in the projected position.
This makes it less likely to be detected through astrometry.
We also tested the false positive rate of the \texttt{combofit} tool and this clearly confirmed the effectiveness of the tool: from the 100~000 single stars, none are classified as a reliable astrometric binary.

To correct for the biases introduced by the tool, we weight each observation with the detection probability of \texttt{combofit}.
Each weight $w$ is defined as $w$ = 1/$P_{\mathrm{detect}}(P_{\mathrm{orb}},M_1,d)$ where $M_1$ is the primary mass, $P_\mathrm{orb}$ is the orbital period of the system and $d$ is the distance as given in \citet{rix_stellar_2026}.

\begin{figure}
    \centering
    \includegraphics[width=0.92\linewidth]{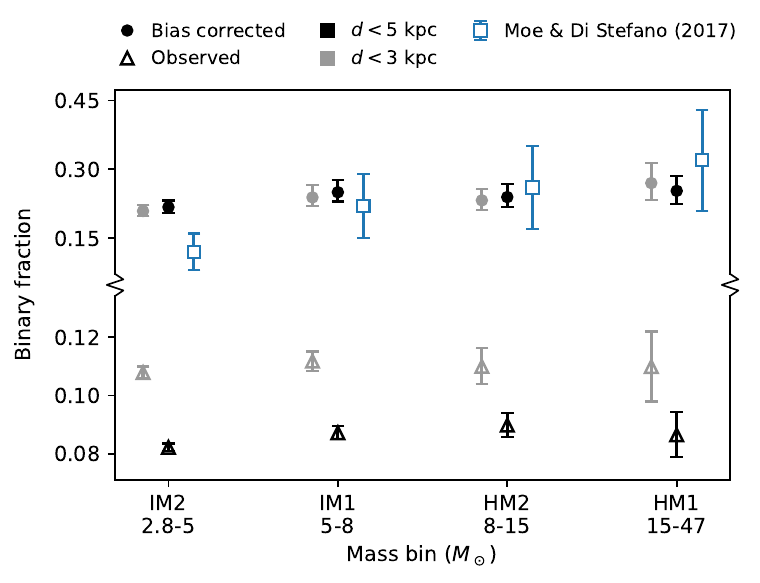}
    \caption{Observed and bias corrected binary fraction for each mass bin. Results from \citet{moeMindYourPs2017a} with $\log P$ between 2.5 and 3.5 are shown as comparison.}
    \label{fig:bf}
\end{figure}

\section{Results}
\label{sec:results}

\subsection{Final binary sample}
\label{sect:final_sample}
To ensure that our sample is as complete, unbiased, and homogeneous as possible, we also adopted a distance cut for our final sample.
We only considered the results of binaries with a distance shorter than 5 kpc.
This cut-off value is decided based on the recovery fraction of \texttt{combofit} and the distance distribution of our sample. 
The recovery fraction of \texttt{combofit} significantly decreases with the distances.
To reduce the risk of overcompensating for the missing targets with our bias correction, we decided to remove the targets that are too far away and create a distance-limited sample.
A cut at 5 kpc corresponds to a recovery fraction $\geq$ 20\% (Fig.~\ref{fig:corner_mock}).
This 5 kpc cut is also justified by the distance distribution of our sample.
In Fig.~\ref{fig:hdi_distances} it is shown that distances up to 5 kpc cover the 1$\sigma$ high density interval (HDI) of the overall sample. 
To summarize, the resulting sample of binaries that we use to infer distributions went through the astrometry cuts described in Eq.~\ref{eq:quality_cuts}, the distance cut of $d$ < 5 kpc, and the removal of the binaries with an orbital period inside the alias gap windows as discussed in  Sect.~\ref{sect:alias} and Eq.~\ref{eq:aliases}.
The final number of binaries is listed in $N_\mathrm{binaries}$ in Table~\ref{tab:massbins}.
Additionally, we also tested if a different distance cut would result in differing results. 
This has been tested with an additional cut at 3 kpc.
The results are shown in Appendix \ref{app:fig} for comparison.

\begin{figure}
    \centering
    \includegraphics[width=\linewidth]{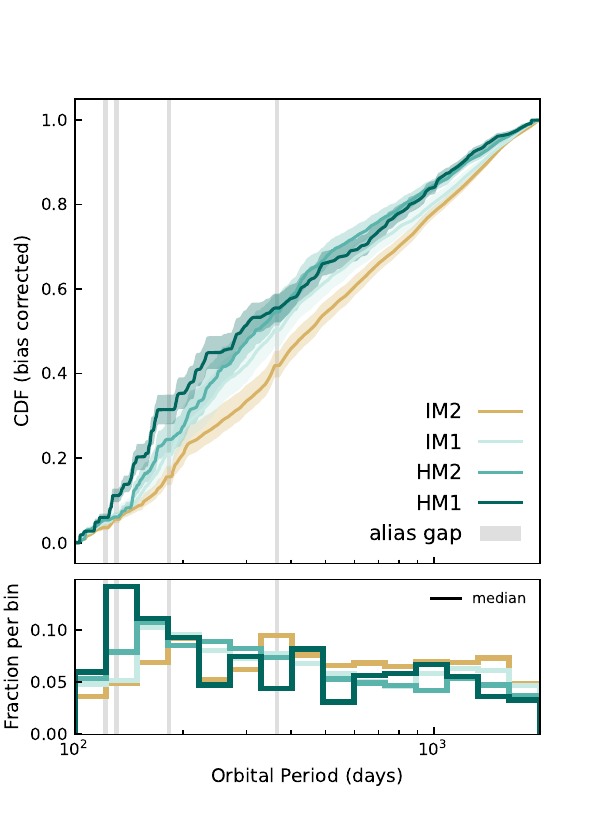}
    \caption{Bias corrected orbital period distributions of the \Gaias DR4 astrometric binaries in our sample, per primary mass bin: HM1 (15--47 $M_\odot$), HM2 (8--15$M_\odot$), IM1 (5--8 $M_\odot$), and IM2 (2.8--5 $M_\odot$), plus all mass bins combined (black). Grey vertical bands mark the period windows ($\pm 1.5\%$) around the Gaia scanning-law alias periods. \textit{Top:} cumulative distribution functions between 100 and 1975.7 days, this upper limit is set by the \Gaias DR4 time baseline and \texttt{combofit}'s detection sensitivity. The shaded regions indicate the 1$\sigma$ range coming from the Monte Carlo realisations. \textit{Bottom:} the corresponding histograms of the median value of the Monte Carlo realisations.}
    \label{fig:cdf_period}
\end{figure}

\begin{figure*}
    \centering
    \includegraphics[width=\linewidth]{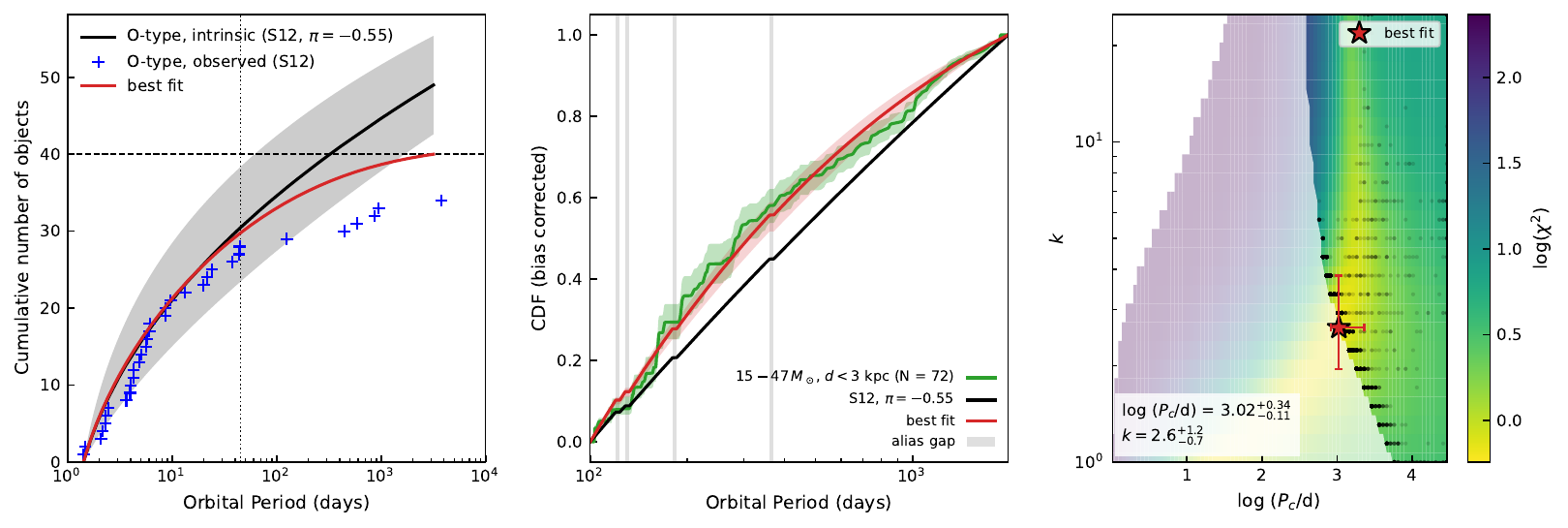}
    \caption{Best fitting model (Eq.~\ref{eq:period}) with $\pi$ fixed at -0.55 from S12. We require the model to predict at least 40 objects over the S12 period range. The best fit is always indicated in red. \textit{Left:} cumulative number of objects against orbital period over the S12 period range. \textit{Middle:} bias corrected cumulative distribution renormalised over our period window (100--1975.7 days) with the alias gaps excluded. \textit{Right:} $\chi^2$ of the different models for different values of $P_c$ and $k$. }
    \label{fig:S12_comparison}
\end{figure*}

\begin{figure}
    \centering
    \includegraphics[width=0.8\linewidth]{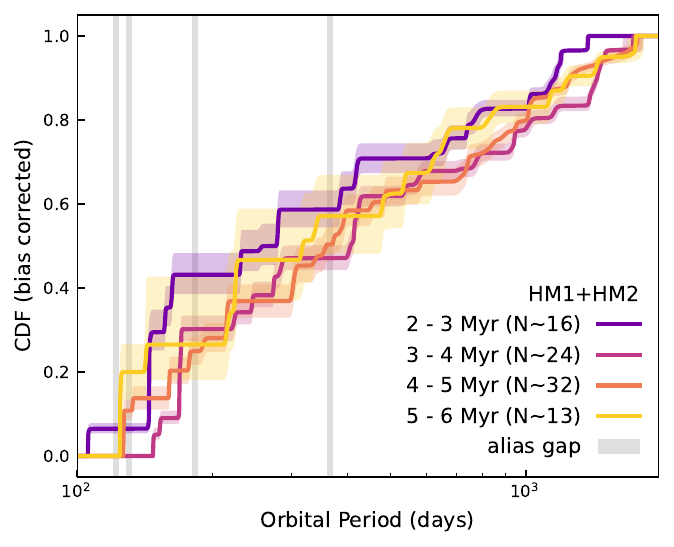}
    \caption{Bias corrected cumulative distribution of the orbital periods of the \Gaias DR4 astrometric binaries with primary masses of 8--47 $M_\odot$ (HM1+HM2), split by the isochrone-posterior age of the primary into bins between 1 and 5 Myr. Solid line shows the median of the Monte Carlo realisations, shaded bands the 1$\sigma$ range. The legend gives the median number of binaries per age bin across the realisations.  Orbital period limits and alias gaps are defined as in Fig.~\ref{fig:cdf_period}.}
    \label{fig:age_cdf_young}
\end{figure}

\subsection{Binary fraction}
\label{sect:bf}
Once we had all the astrometric solutions of these systems, we computed the binary fractions for each mass bin.
Therefore, this binary fraction only accounts for binaries with an orbital period between 100 days and $\sim$2~000 days, excluding the alias period gaps mentioned in Sect.~\ref{sect:alias}.
All the results in this section have been bias corrected using the probabilities as weights as described in Sect~\ref{sect:mock}.
However, one should remember that these intrinsic distributions are only representative for binaries within the abovementioned period range. 
The binary fraction results are shown in Fig.~\ref{fig:bf}.
For comparison we also added the companion frequency from \citet{moeMindYourPs2017a} for orbital periods with $\log P$ between 2.5 and 3.5.
This orbital period range does not completely overlap with our orbital period range ($\log P = $ 2.0--3.3), so this comparison is intended as guidance and should not be interpreted as a quantitative comparison. 
We notice that although the binary fractions observed within 3 or 5 kpc significantly differ from each other, the bias corrected always returns a similar value as the ones reported in \citet{moeMindYourPs2017a}.
From the 5 (3) kpc distance cut we find the following binary fractions: HM1 has a binary fraction of $0.25\pm0.03$ ($0.27\pm0.04$), HM2 gives $0.24^{+0.03}_{-0.02}$ ($0.23\pm 0.02$), IM1 gives $0.25^{+0.03}_{-0.02}$ ($0.24^{+0.03}_{-0.02}$), and IM2 gives $0.217^{+0.015}_{-0.012}$ ($0.209^{+0.013}_{-0.011}$).
The results of the 3 and 5 kpc distance cuts all agree with each other within their uncertainties.
We also note that the uncertainties from our sample are 3 to 5 times smaller than the values reported in \citet{moeMindYourPs2017a}.

\begin{figure*}
    \centering
    \includegraphics[width=0.9\linewidth]{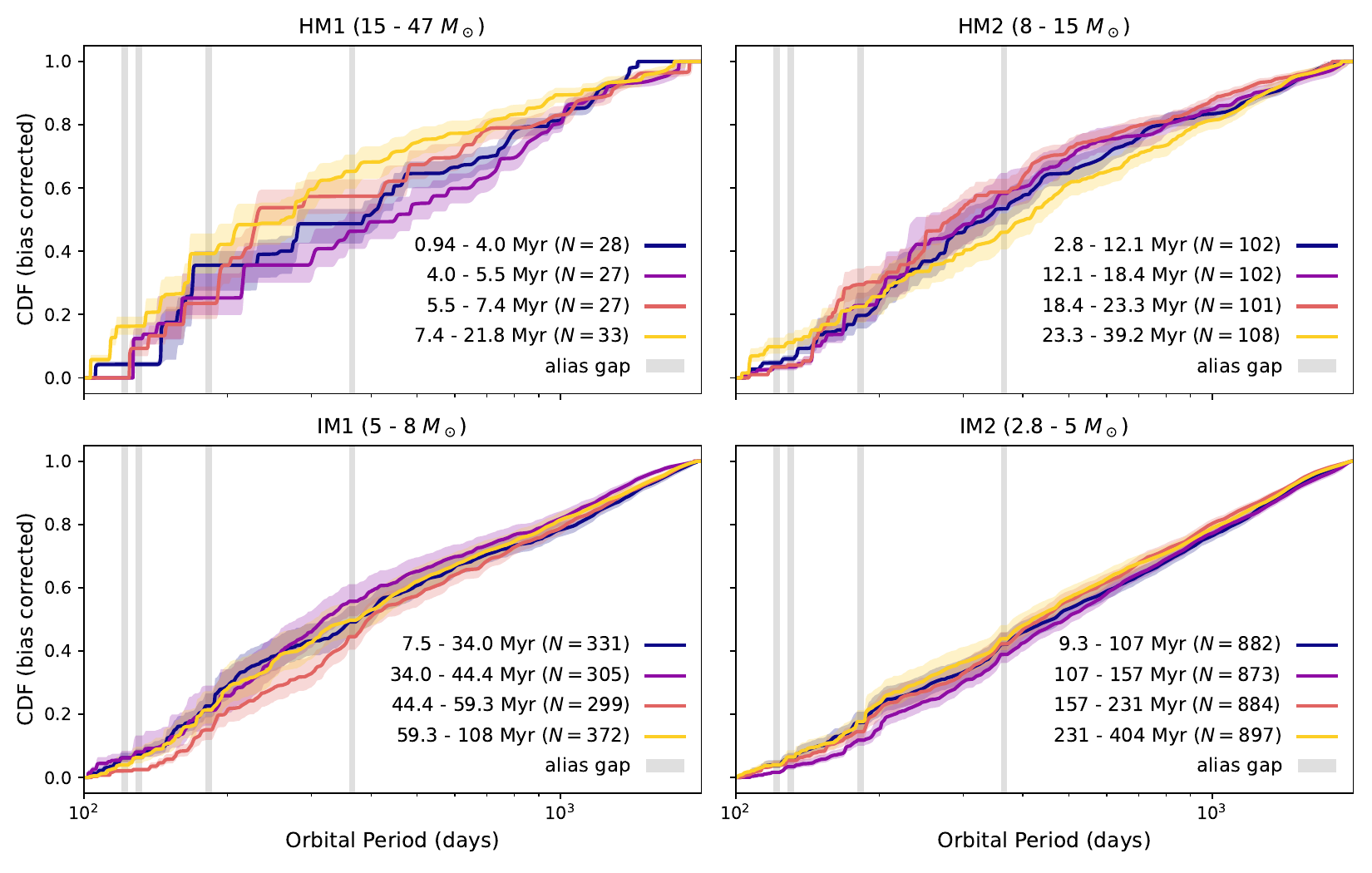}
    \caption{Bias corrected cumulative orbital period distributions as a function of age for each primary mass bin. In each panel, the binaries are divided into four age bins defined by the quartiles of their age distribution, so that each bin contains roughly the same number of binaries, so the age bins differ between panels. Solid lines, shaded regions and grey vertical bands are similar to Fig.~\ref{fig:cdf_period}.}
    \label{fig:age_mass_bins}
\end{figure*}

\subsection{Orbital period distribution}
Fig.~\ref{fig:cdf_period} shows the cumulative orbital period distributions of the reliable binaries in our sample for four primary mass bins: HM1 (15-47 $M_\odot$), HM2 (8-15$M_\odot$), IM1 (5-8 $M_\odot$), and IM2 (2.8-5 $M_\odot$). 
The distributions are corrected for observational biases, each binary is weighted by the inverse of its detection probability at the fitted period $P_\mathrm{orb}$ and distance $d$. 
This bias correction is derived per mass bin from our mock catalog (Sect.~\ref{sect:mock}). 
The CDFs cover periods from 100 days to the long period limit (1975.7 days) set by the time baseline of \Gaias DR4 and the maximum orbital period found from the astrometric solutions.
Orbital solutions with a period within $\pm 1.5\%$ of a \Gaias alias period were excluded, because they are likely spurious.
These orbital period windows are shaded in Fig.~\ref{fig:cdf_period}.
Orbital solutions in these windows were excluded, so the CDFs are flat there and the histogram bins that overlap them are slightly suppressed.
The uncertainty bands give the 1$\sigma$ range over 5~000 Monte Carlo realisations.
Each realisation redraws the orbital period within its uncertainties, the primary masses (which may move stars between mass bins) and the detection curve calculated for \texttt{combofit} using our mock catalogue.
The distributions of the four mass bins show a transition towards shorter orbital periods for the most massive systems (HM1, 15--47 $M_\odot$).
The histogram also shows that the most massive systems are more likely in binaries with an orbital period shorter than $\sim$300 days compared to the targets in IM2 (2.8--5 $M_\odot$).
We also notice a smooth transition in the orbital period distributions between HM1 and IM2, wherein the more massive the primary, the more likely it is to be in a shorter period binary system.

To compare our results directly with the O-type binary population of \citet{sanaBinaryInteractionDominates2012b}, from now on referred to as S12, we use the results from our HM1 (15--47 $M_\odot$) mass bin.
S12 describes the intrinsic distribution of O-type binaries as a power law in $\log P$, i.e., $f_{\log P} \varpropto (\log P/\mathrm{d})^{\pi}$ over a period range of 1.4 d to 3150 days ($0.15 \leq \log (P/\mathrm{d}) \leq 3.5$) with exponent $\pi=-0.55 \pm 0.2$.
This relation needs to be rescaled to the period range we are working in for a fair comparison.
Over our period window ($2.0 \leq \log (P/\mathrm{d}) \leq 3.3$) this form, however, has too little curvature. 
Varying its exponent $\pi$ between -1 and 0 barely changes the renormalised CDF in our orbital period range.
We therefore multiply the power law by a cut-off term that is negligible at short periods and only suppresses the distribution above a characteristic period. 
The model that we adopt can be formulated as:
\begin{multline}
\label{eq:period}
    f(\log P) \propto \left[\log(P/\mathrm{d})\right]^{\pi} \exp\!\left[-\left(\frac{\log(P/\mathrm{d})}{\log(P_c/\mathrm{d})}\right)^{k}\right], \\
    0.15 \le \log(P/\mathrm{d}) \le 3.5
\end{multline}
For $P_c \to \infty$ this reduces to the S12 power law.
For each pair ($P_c, k)$ we define the function in the period range from S12 (Fig.~\ref{fig:S12_comparison}, \textit{left} panel), but we compute the $\chi^2$ from the rescaled version in our orbital period range (Fig.~\ref{fig:S12_comparison}, \textit{middle} panel).
The distribution of these $\chi^2$ values is shown in Fig.~\ref{fig:S12_comparison} (\textit{right} panel), where the fainter shaded region shows the functions that would return a lower number of intrinsic binaries than were observed in S12.
This gives us a best fit of $\log (P_c/\mathrm{d}) = 3.0^{+0.3}_{-0.11}$ and $k = 2.6^{+1.2}_{-0.7}$.

\subsection{Age dependencies}
To investigate whether the orbital period distribution of massive binaries changes within the age of 2 to 6 Myr, we combine the HM1 and HM2 mass bins (8--47 $M_\odot$) to increase the number of systems per age bin. 
The age bin of 1--2 Myr is not included, because the number of systems in that age bin was limited to 3 targets, which is not enough to interpret a CDF.
For these results we did 5~000 Monte Carlo realisations, where we resampled the period and masses within their uncertainties. 
Even though there is also a large uncertainty on the ages, we do not resample the results within their age uncertainties, and instead fix the ages in all Monte Carlo realisations.
This is done because even though the precise age determination is uncertain, the relative age differences should still represent the actual properties of those systems. 
This is because the masses are all similar and age fitting is based on isochrones.
As we are mostly interested in the relative comparison between younger and older systems, the absolute number is less of importance for this project.
After these Monte Carlo realisations, we take the median and 1$\sigma$ results to show the CDFs.
Fig.~\ref{fig:age_cdf_young} shows the bias corrected CDF of each age bin of the orbital period (in the same orbital period ranges as described in Sect.~\ref{sect:final_sample}).
As in Fig.~\ref{fig:cdf_period}, the period CDF is normalised to unity within this period and range and the alias gaps are excluded.
The legend gives the median number of binaries per age bin. 
Within the uncertainties, we cannot visually identify a specific trend towards shorter or longer periods as a function of age.


To separate age effects from mass effects, we also examine the period distribution as a function of age within each mass bin (Fig.~\ref{fig:age_mass_bins}).
In comparison to the previous analysis, we do not combine the HM1 and HM2 mass bins, and we do not limit the sample to ages between 1 and 6 Myr.
Now, the full range of mass bins and ages is used.
Because stars of different masses have different lifetimes, and therefore occupy different age ranges in our sample, we define the age bins separately for each mass bin.
We use four bins which are defined by the quartiles of the age distributions per mass bin.
The higher mass bins therefore cover systematically younger ages (e.g. HM1,  15--47 $M_\odot$: $\sim$2--22 Myr) than the intermediate mass bins (e.g. IM1, 5--8 $M_\odot$: 7--108 Myr).
Therefore, comparisons are only meaningful between age bins so within the same panel.
As before, the period, mass, and detection probability are resampled in Monte Carlo realisations.
While the uncertainties are larger for HM1, we do see from HM2 (8--15$M_\odot$), IM1 (5--8 $M_\odot$), and IM2 (2.8--5 $M_\odot$), that there seems to be no age dependence in the orbital period distributions.

\begin{figure}
    \centering
    \includegraphics[width=0.95\linewidth]{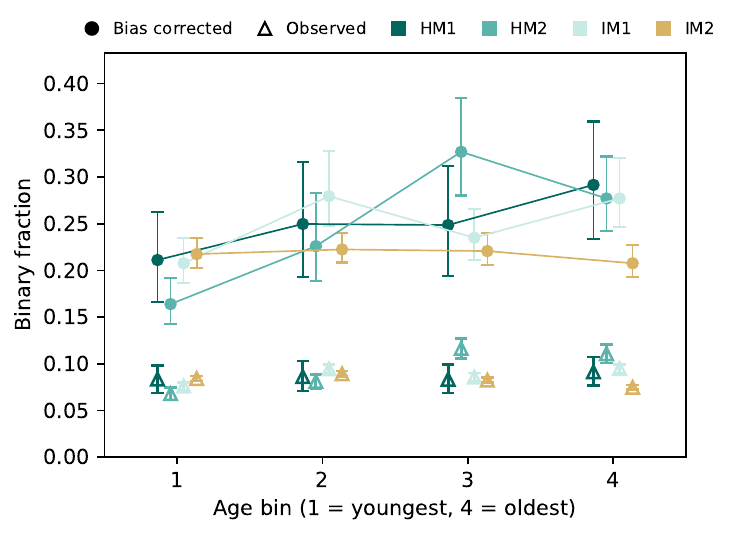}
    \caption{Binary fraction of the four mass bins as a function of age. For each mass bin, the age bins are defined as in Fig.~\ref{fig:age_mass_bins} and they can not be compared within different mass bins.}
    \label{fig:bf_ages}
\end{figure}

Lastly, we investigate whether the binary fraction depends on age within each mass bin, using the age bins defined in Fig.~\ref{fig:age_mass_bins}. 
Because these age bins differ between mass bins, we only compare the age bins within each mass bin, and do not compare across mass bins.
The results are shown in Fig.~\ref{fig:bf_ages}.
Although the oldest age bins show a slightly higher binary fraction than the youngest one for HM1, HM2, and IM1, these differences are within their uncertainties.
From these results we can therefore not deduce an age dependence of the binary fraction.

\section{Discussion \& conclusion}
\label{sec:disc}

\subsection{Orbital period distribution}
From our results in Fig.~\ref{fig:S12_comparison} we obtain a cumulative distribution function of binaries given as:
\begin{multline}
\label{eq:period}
    f(\log P) \propto \left[\log(P/\mathrm{d})\right]^{-0.55} \exp\!\left[-\left(\frac{\log(P/\mathrm{d})}{3.0}\right)^{2.6}\right], \\
    0.15 \le \log(P/\mathrm{d}) \le 3.5
\end{multline}
Where the fitted values for $P_c$ and $k$ are given by $\log(P_c/\mathrm{d}) = 3.02^{+0.3}_{-0.11}$ and $k = 2.6^{+1.2}_{-0.7}$ 
The value for $\pi$ has been kept fixed from S12, as this parameter has negligible influence on our orbital period range and we can therefore not further constrain this parameter. 
We do, however, note that we need the additional exponential factor in Eq.~\ref{eq:period} to reproduce the observed orbital period distribution for periods between 100 and $\sim$2~000 days in our sample.
In comparison to the previously heavily used power law with $\pi =-0.55$, we now see that this does not agree with the observations of longer period binaries.
As the sample of S12 only contained 6 binaries with an orbital period above 100 days, the advent of \Gaias DR4 significantly improved our observational constraints, as we now have 72 analysed binaries with a mass above 15 $M_\odot$ and an orbital period above 100 days within 3kpc.
This is particularly relevant for population synthesis and binary evolution studies,
which commonly draw initial orbital periods from the S12 power law \citep[e.g.,][]{demink_incidence_2014}.
Our results indicate that, beyond $P \sim$100 days, this power law deviates from the observed distribution.
As the exponential factor in Eq.~\ref{eq:period} only matters for $\log(P/\mathrm{d}) \gtrsim 2.5$, it can be added to the S12 distribution without changing the predictions for short period systems.
Future surveys such as \Gaias DR5 are still required and will be able to further constrain the distribution for long period binaries ($>$ 2~000 days).

\begin{figure}
    \centering
    \includegraphics[width=0.8\linewidth]{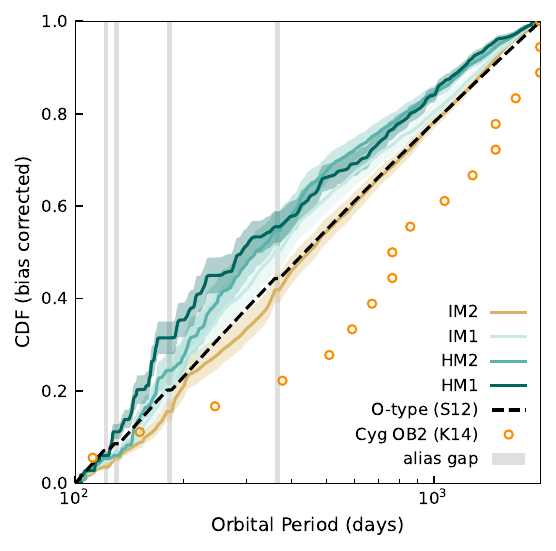}
    \caption{Bias corrected orbital period distributions as described in Fig.~\ref{fig:cdf_period}. The black dashed line is the intrinsic period distribution of Galactic O-type binaries of S12. The open circles are the completeness corrected period distribution of the unbiased Cyg OB2 sample of \citet[][their Fig. 31]{kobulnickyCOMPLETESTATISTICSMASSIVE2014} rescaled to our period window.}
    \label{fig:ecdf_S12_K14}
\end{figure}

Fig.~\ref{fig:ecdf_S12_K14} also compares our period distributions with the Cyg~OB2 radial velocity survey of \citet{kobulnickyCOMPLETESTATISTICSMASSIVE2014}, which provides one of the few other samples of massive binaries with orbital solutions beyond $\sim$100 days.
Over the period range in common, our distributions differ significantly from each other.
Our CDFs rise faster than the S12 power law at short periods, while the Cyg~OB2 systems are concentrated at the long period end.
Part of this difference may be statistical. 
Only $<20$ binaries of the Cyg~OB2 sample fall within this orbital period range.
Differences in selection may also contribute. 
The two samples are detected with different techniques. Spectroscopic orbits favour systems with large velocity amplitudes and, for double-lined spectroscopic systems, mass ratios close to unity, whereas \Gaias astrometry is most sensitive to unequal mass systems, whose photocentre moves the most.
If the mass ratio distribution changes with orbital period, as suggested by \citet{moeMindYourPs2017a}, the two techniques could sample different parts of the binary population at long periods.
A physical difference between the populations cannot be excluded either.
Cyg~OB2 is a young association of a few Myr, whereas our sample consists mostly of field stars.
However, our high mass sample covers similar ages, and we find no age dependence of the period distribution, which argues against age as the main cause for this discrepancy (if we would compare with other field stars).
Larger samples of long period massive binaries, both in young associations and in the field, will be needed to establish whether the difference between Cyg~OB2 and our sample reflects actual effects of the environments or if it is a result of the different selections in the two surveys.

\subsection{Age dependencies}
To test whether the orbital period distribution depends on age, we divided the binaries in different mass bins and different age bins in Fig.~\ref{fig:age_cdf_young} and Fig.~\ref{fig:age_mass_bins}.
Within each figure panel, we compared the bias corrected period distributions of the age bins with a $k$-sample Kuiper statistic.
We compared each age bin with every other age bin of the mass bin by computing the Kuiper distance between their weighted cumulative period distributions, and selected the largest of these distances as the statistic of this mass bin. 
Before taking the maximum, each Kuiper distance was scaled by the square root of the effective number of binaries in the pair.
The effective number of binaries is defined as $N_\mathrm{eff} = (\sum w_i)^2 / \sum w_i^2$ with $w_i$ the weights of its binaries.
This number equals the actual number of binaries when all weights are equal and becomes smaller when a few binaries carry most of the weight.

Afterwards, we evaluated the significance of this with a permutation test.
For this permutation test, the ages were randomly shuffled among the binaries of the mass bin while each binary kept its period and weight.
This shuffling removed any correlation between period and age but preserved the sample, its weights, and the number of binaries per age bin.
Therefore, this shuffled sample will show the values that we would expect from chance alone, when there is no correlation present.
To include the uncertainties on our parameters as well, we repeated the test in 300 Monte Carlo realisations of the period, masses, and distances, with 500 permutations for each realisation, and combined them into a single $p$ value.
This $p$ value represented the fraction of all permutations that give a Kuiper statistic at least as large as the observed one.
It represents the probability of finding differences between the age bins at least as large as observed if the period distribution did not depend on age.
A small value ($p < 0.05$, and in particular $p<0.01$) would indicate that the observed differences are unlikely to arise by chance and would thus point to an age dependence.
If the period distribution is independent of age, $p$ is equally likely to take any value between 0 and 1, so values well above 0.05 mean the observed differences are fully consistent with random fluctuations.
The results are listed in Table~\ref{tab:age_test}.
None of the mass bins show a significant age dependence. 
The $p$ value ranges from 0.12 to 0.82 for the sample within 3 kpc, and from 0.38 to 0.96 for the one within 5 kpc, all well above the 0.05 threshold.
The period distributions of our binaries are therefore consistent with being independent of age over the age ranges probed.
We do note that the youngest and oldest age bins of the high mass bins contain only $\sim$10--30 binaries, so only large differences between their period distributions would have been detected in this way.

\begin{table}
    \caption{Permutation test for an age dependence of the orbital period distribution.}
    \label{tab:age_test}
    \centering
    \begin{tabular}{ccccc}
    \hline \hline
                & \multicolumn{2}{c}{$d < 3$~kpc} & \multicolumn{2}{c}{$d < 5$~kpc} \\
         Label  & Age range & $p$ & Age range & $p$ \\
                & [Myr]     &     & [Myr]     &     \\
    \hline
         HM1     & 1.8 -- 11.3 & 0.56 & 2.1 -- 21.8 & 0.87 \\
         HM2     & 2.8 -- 39.2 & 0.72 & 2.8 -- 39.2 & 0.38 \\
         IM1     & 7.5 -- 108  & 0.12 & 7.5 -- 108  & 0.47 \\
         IM2     & 23.6 -- 390 & 0.29 & 23.8 -- 404 & 0.43 \\
         HM1+HM2 & 2 -- 6      & 0.82 & 2 -- 6      & 0.96 \\
    \hline
    \end{tabular}
    \tablefoot{For each mass bin, the binaries are divided into four age bins spanning the age range; HM1+HM2  (8--47 $M_\odot$) combines both high mass bins in 1 Myr age bins. $p$ is the combined permutation $p$-value of the $k$-sample Kuiper statistic under the null hypothesis that the orbital period is independent of age, obtained from 500 random permutations of the ages in each of 300 Monte Carlo realisations of the periods, masses and distances.}
\end{table}

It is known that massive close binaries are unlikely to form at their present separations.
Both core and disc fragmentation produce companions at separations of tens to hundreds of au \citep{offnerOriginEvolutionMultiple2022a}.
Therefore, the close systems observed on the main sequence are thought to have migrated inwards early in their evolution, through accretion, interaction with the surrounding gas, and possibly dynamical interactions with other members of their birth environment \citep{bonnellMassiveStarFormation2004, kratterROLEDISKSFORMATION2010, tokovininFormationCloseBinaries2020}. 
However, there are also analytical models of alternative scenarios that are proposed to create close massive binaries \citep[e.g.,][]{lund_formation_2018}.
Observational support of this early migration scenario has been obtained from the very young ($<1$ Myr) region M17.
In this region the massive stars showed a lack of short period systems \citep{sanaDearthShortperiodMassive2017} despite a high intrinsic binary fraction \citep{ramirez-tannusSpectroscopicBinaryFraction2024}, suggesting that the binaries are present but still on wider orbits.
\citet{ramirez-tannusRelationRadialVelocity2021a} found that the radial velocity dispersion of massive stars in young clusters increases with cluster age, and interpreted this as binaries hardening from wide to close orbits within the first $\sim$1--2 Myr.
Our youngest age bins start at $\sim$2 Myr (Table~\ref{tab:age_test}).
The absence of an age dependence between 2 and 6~Myr could therefore be consistent with a scenario in which migration is largely completed before the binaries enter our sample.
In other words, our sample probed the period distribution after the migration phase, rather than the migration itself.

At face value, however, our results appear to be in tension with \citet{ramirez-tannusRelationRadialVelocity2021a}, who inferred that the minimum orbital period of massive binaries keeps decreasing until $\sim$6~Myr, from $\sim$9.5 years at an age of 1~Myr, to periods of $\sim$1.4 days at 6~Myr.
In this scenario, the minimum period should go through our entire period range of $\sim$100--2~000 days within the age range covered by our sample.
Our youngest age bins should then show a significant lack of binaries with periods below this minimum, but we 
find no such differences.
Several factors may contribute to this discrepancy.
First, the minimum period of \citet{ramirez-tannusRelationRadialVelocity2021a} is not measured directly from orbital solutions.
It is inferred from the radial velocity dispersion of several clusters, assuming a binary fraction and a fixed shape of the period distributions in which only the minimum period varies.
Second, the youngest age bins of our sample are small, containing only $\sim$10--30 binaries each, and the isochrone age of young massive main sequence stars are uncertain.
Binaries can therefore be assigned to the wrong age bin, which dilutes a sharp transition in age, although it is unlikely to erase it completely.
Finally, the samples come from different environments. 
The velocity dispersions of \citet{ramirez-tannusRelationRadialVelocity2021a} were measured for cluster members, whereas our sample consists mostly of field stars. Should the migration process be driven by the environment (e.g.\ cluster dynamics), then our
sample might be less sensitive to it than that of \citeauthor{ramirez-tannusRelationRadialVelocity2021a}. Our results therefore neither confirm nor exclude continued hardening after $\sim$2~Myr, but they do show that any such evolution does not significantly alter the overall period distribution of massive binaries over this age range for this sample dominated by field stars.

For the intermediate mass binaries, our age bins extend to considerably older ages. 
Up to $\sim$110~Myr for IM1 (5--8~M$_\odot$) and $\sim$400~Myr for IM2 (2.8--5~M$_\odot$). 
These ages correspond to a substantial fraction of the main sequence lifetime of such stars, roughly 55--180~Myr for 5--8~M$_\odot$ and 180--750~Myr for 2.8--5~M$_\odot$, so the oldest bins contain stars approaching the end of the main sequence.
The absence of age dependence in IM1 and IM2 thus indicates that the period distribution of intermediate mass binaries set early and remains largely unchanged during most of the main sequence, with binary interactions mostly affecting systems at short periods or at later evolutionary stages than those probed here \citep{marchantEvolutionMassiveBinary2024a}.

Our sample consists mostly of field stars, whereas many of the comparison studies above targeted young clusters and associations.
In a sample of field stars we are more sensitive to runaways than in studies that have focused on clusters.
Field massive stars are thought to originate in clusters, either through the gradual dispersal of their birth environments or through dynamical ejections as runaway stars \citep{fujii_origin_2011, gvaramadze_field_2012, stoopTwoWavesMassive2024}.
Therefore, field O~stars show lower binary fractions than their counterparts in clusters \citep{masonHIGHANGULARRESOLUTION2009}, and our sample provides a lower limit to the birth binary fraction.
In future work it would be interesting to investigate the age dependency further in young clusters and associations to see how this would compare to our results from field stars.

Finally, our results show that the orbital period distribution of massive and intermediate mass binaries depends on primary mass but shows no detectable dependence on age between $\sim$2 and $\sim$400~Myr.
This suggests that the period distribution is established early, within the first few Myr, and is not significantly modified afterwards during the main sequence.

\section*{Acknowledgments}
Some code was drafted using generative AI tools, especially for visualization purposes.
All prompts were provided by the author, and all AI-generated content was reviewed and approved by the author before being included. 
No generative AI was used without human review.
This work has made use of data from the European Space Agency (ESA) mission
{\it Gaia} (\url{https://www.cosmos.esa.int/gaia}), processed by the {\it Gaia}
Data Processing and Analysis Consortium (DPAC,
\url{https://www.cosmos.esa.int/web/gaia/dpac/consortium}). Funding for the DPAC
has been provided by national institutions, in particular the institutions
participating in the {\it Gaia} Multilateral Agreement.
This research is supported by the Flemish Government under the long-term structural Methusalem funding program, project SOUL: Stellar evolution in full glory, grant METH/24/012 at KU Leuven.

\bibliographystyle{aa}
\bibliography{references-2}

\begin{appendix}

\onecolumn
\section{Additional figures}
\label{app:fig}

\begin{figure*}[h]
    \centering
    \includegraphics[width=0.9\linewidth]{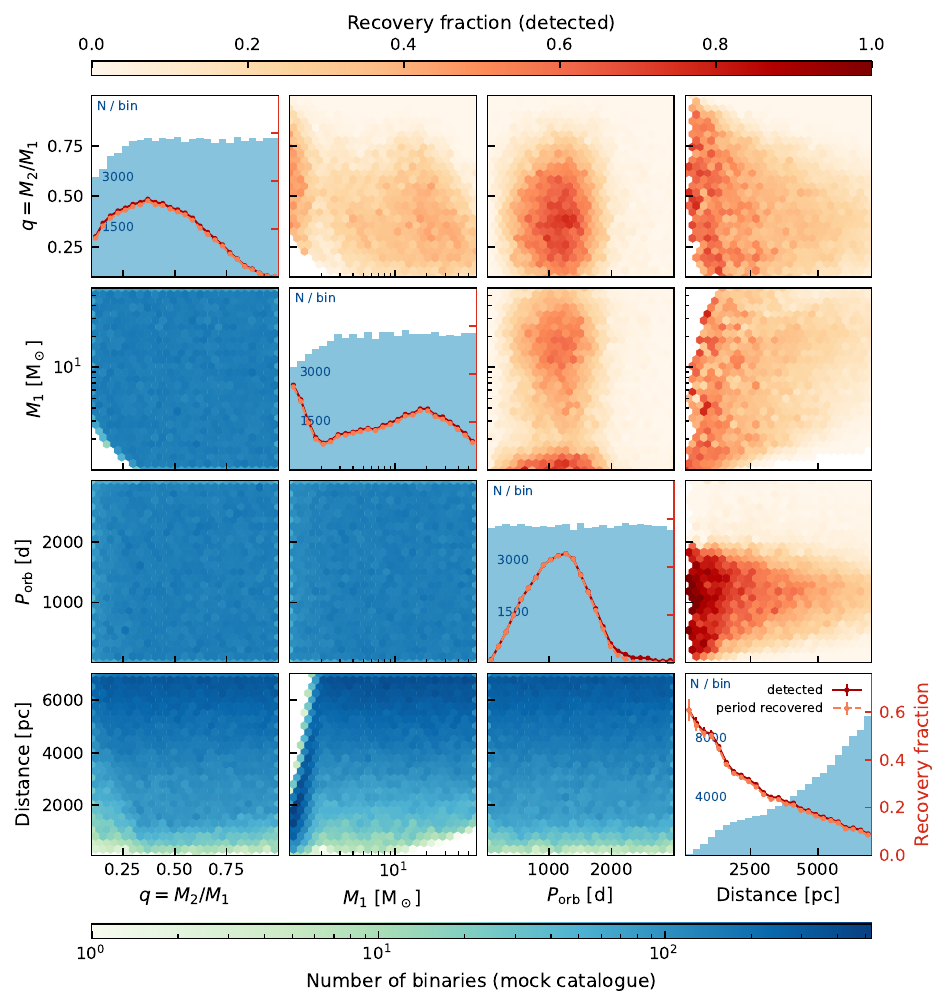}
    \caption{Input parameters and recovery with \combofit of the 100~000 binaries in the mock catalogue. The parameters listed are mass ratio $q=M_2/M_1$, primary mass $M_1$, orbital period $P_\mathrm{orb}$ and distance $d$. \textit{Lower triangle:} color scaled according to number of input binaries per hexagon bin. \textit{Upper triangle:} color scaled according to fraction of binaries detected with \combofit. \textit{Diagonal:} histograms of the four parameters, blue is number of input binaries per bin, red and orange curves should be read on the right-hand axis and represent the fraction of detected and correctly recovered binaries.}
    \label{fig:corner_mock}
\end{figure*}

\twocolumn
\begin{figure}
    \centering
    \includegraphics[width=\linewidth]{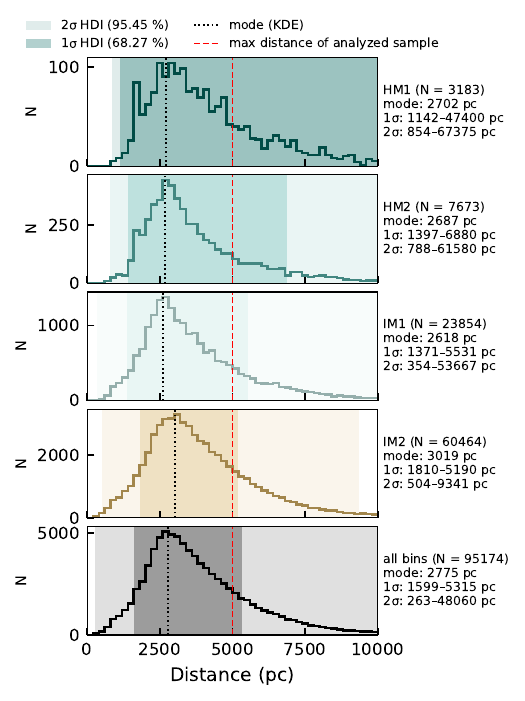}
    \caption{Distance distributions of the sample per mass bin and for all mass bins together (bottom panel) with their 1$\sigma$ and 2$\sigma$ HDI. The red dashed line marks the 5 kpc upper limit of the analysed sample.}
    \label{fig:hdi_distances}
\end{figure}

\begin{figure}
    \centering
    \includegraphics[width=\linewidth]{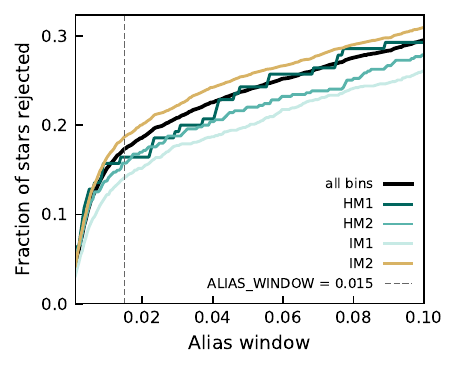}
    \caption{Fraction of rejected stars as a function of the width of the alias gap for the different mass bins. The dashed line marks the adopted alias window of 1.5\%. }
    \label{fig:alias_window}
\end{figure}

\begin{figure}
    \centering
    \includegraphics[width=\linewidth]{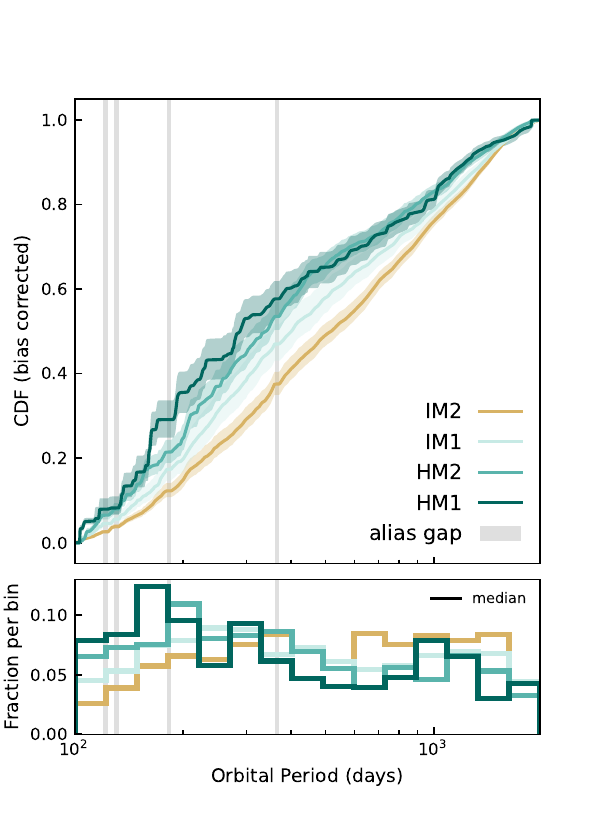}
    \caption{Similar to Fig.~\ref{fig:cdf_period} but with a sample selection cut at 3 kpc instead of 5 kpc.}
    \label{fig:3kpc_cdf_period}
\end{figure}

\begin{figure}
    \centering
    \includegraphics[width=0.85\linewidth]{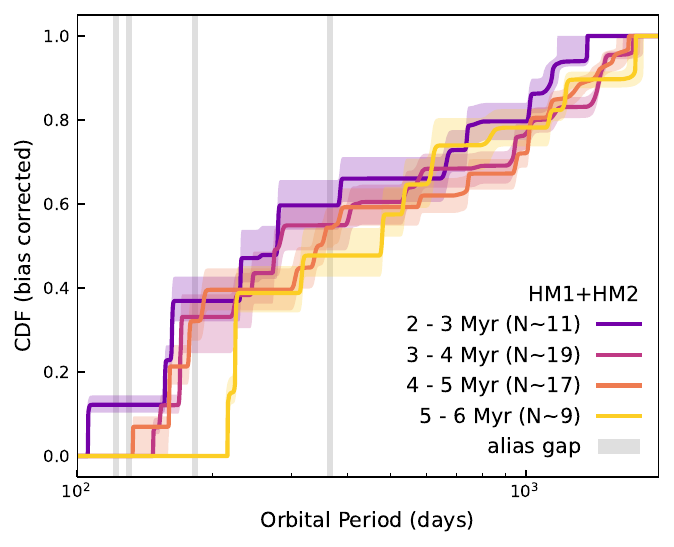}
    \caption{Similar to Fig.~\ref{fig:age_cdf_young}} but with a sample selection cut at 3 kpc instead of 5 kpc.
    \label{fig:3kpc_age_young}
\end{figure}

\begin{figure*}
    \centering
    \includegraphics[width=\linewidth]{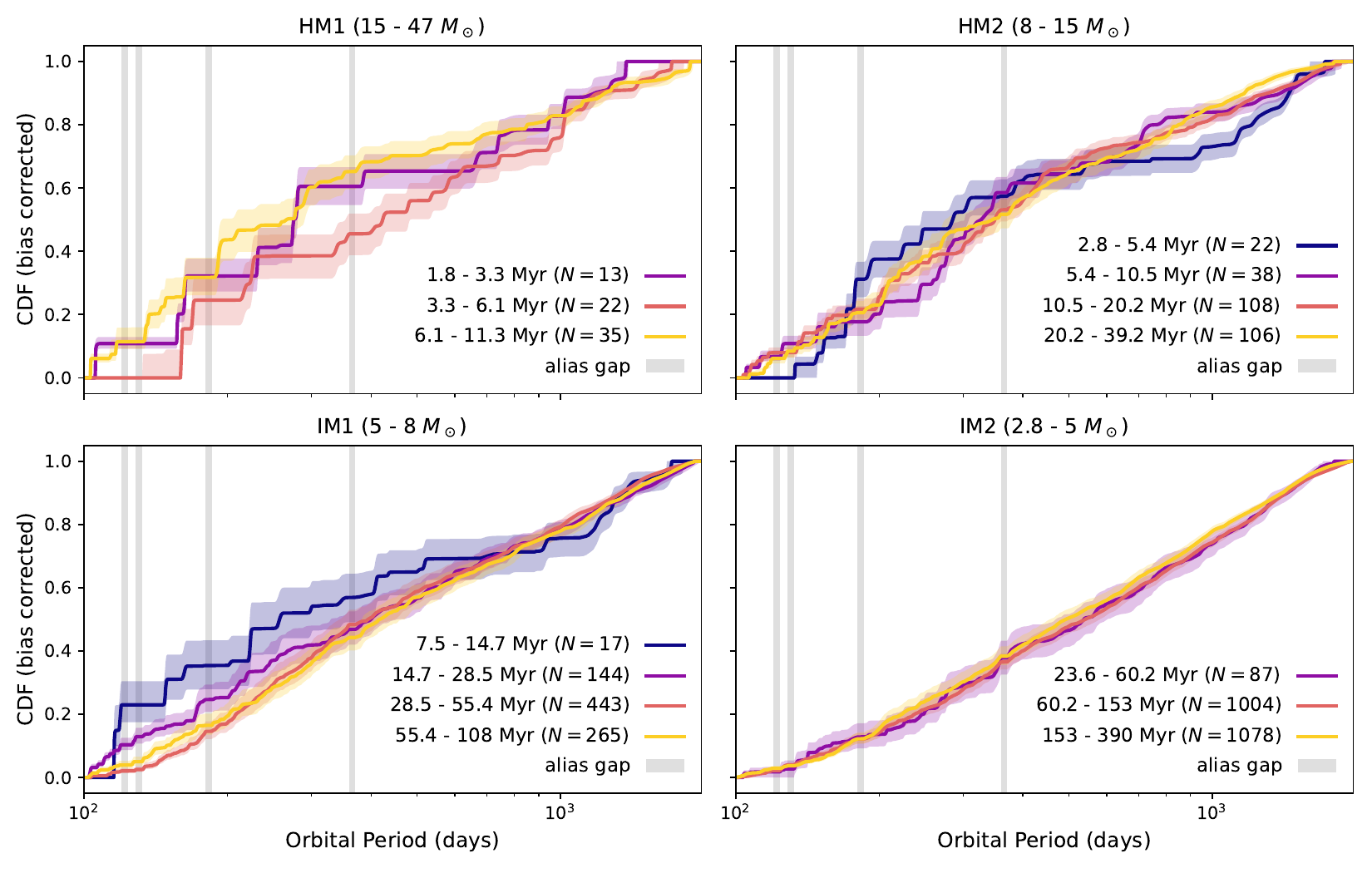}
    \caption{Similar to Fig.~\ref{fig:age_mass_bins} but with a sample selection cut at 3 kpc instead of 5 kpc.}
    \label{fig:3kpc_age_mass}
\end{figure*}

\end{appendix}
\end{document}